# Scaling Properties of Fisher Information in COVID-19 Time Series

Hrvoje Štefančić [1] and Heriberto Cabezas [2,3]

[1] Catholic University of Croatia, School of Medicine and Faculty of Engineering, Ilica 244, 10000 Zagreb, Croatia

[2] Széchenyi István University, Department of Applied Sustainability, Egyetem tér 1, 9026 Győr, Hungary

[3] Vishwamitra Research Institute, 2714 Crystal Way, Crystal Lake, Illinois 60012, USA

**Abstract**

**Fisher information measures important insights into the dynamics of various complex systems. Similarities of Fisher information calculated for different systems may indicate universalities of their corresponding stochastic dynamics. Using the publicly available COVID-19 time series, Fisher information is calculated for the World and several countries. The cumulative probability distributions of the Fisher information integrand normalized by the median value show considerable similarities in their mathematical form. In particular, they all exhibit power-law segments with exponents around the interval from -0.2 to -0.3. The importance of these results for controllability and predictability of system dynamics is discussed. Promising directions of future research are outlined, including origins of the observed similarities, applications to other datasets in other fields of science and society, and extensions to other information measures.**

## 1 Introduction

Epidemic spreading is one of the most important examples of human collective dynamics. Many past epidemics and pandemics, and their deep impact on societies and economies, have been studied extensively [1,2,3,4]. However, the recent pandemic of COVID-19 disease has brought the mechanisms of epidemic dynamics into the focus of interest of a modern super-connected world. Understanding and predicting the change of epidemic numbers, developing models of disease spreading, and extracting model parameters from the data became sought-after capabilities. Various methods and techniques of mathematical epidemiology soon became practically very important. Approaches based on homogeneous mixing (mass action) [5], temporal or static complex networks [6,7,8,9], compartmental models [10], or methodologies of agent-based simulations [11,12] were used to study epidemic spreading, with a particular recent focus on COVID-19 pandemics. What sets the COVID-19 pandemic apart from numerous past epidemics is its realization in the era of the Internet and the huge capacity for epidemic data collection. Specific patterns of epidemic spreading, both spatial and/or temporal, can now be studied in unprecedented detail [13,14,15,16].

[1] hrvoje.stefancic@unicath.hr

[2] cabezas.y.fernandez.heriberto@ga.sze.hu

Quantitative collective human dynamics is nowadays intensively investigated in complex systems science [17]. This interdisciplinary field employs a broad spectrum of methods to study systems as a whole in situations where more standard reductionist approaches are not adequate. Complex systems exhibit patterns in structure and dynamics that cannot be inferred from the behavior of their units. These properties are sometimes referred to as emergent, implying the operation of underlying self-organizing mechanisms [18,19,20]. An especially propulsive subfield of complex systems, strongly relying on the mathematics of graph theory, is the (sub)field of complex networks [21,22,23,24,25]. Complex systems exhibit numerous properties which set them apart from other, non-complex systems. One of the most universal ones is broad probability distributions, sometimes also referred to as fat-tailed distributions. In these distributions, the probabilities of large values are much bigger than expected in Gaussian distributions.

In mathematical epidemiology, the concept of complexity is predominantly present through the complex nature of human interactions. These interactions, such as pathways of epidemic spreading, are usually represented in the form of a (weighted temporal) complex network. Epidemic dynamics is then modeled as a stochastic process on a (weighted temporal) complex network.

An interesting question is whether the manifestation of collective dynamics behind epidemic spreading can be observed in aggregated epidemic numbers, such as time series of daily numbers of newly infected individuals or daily numbers of deceased individuals. In other words, an important question is whether there are signatures of complexity in the outputs at the level of the entire network (or the outputs of individual nodes).

In this paper, we expand on our previous study [26] by considering whether the signatures of complexity are present in the information content of the process at the level of the entire system. We presume that the underlying human interactions are well represented by a temporally weighted network, but assume no knowledge of it.

Contributions of the paper are the following:

- We calculate the integrand of Fisher information of the COVID-19 time series for several countries and the World.

- We present the cumulative distributions of the Fisher information integrand, discuss the broad character (fat tail) of these distributions, test for scale-free segments in cumulative distribution graphs, and extract the exponent of the scale-free segments.
- Compare exponents and discuss possible universality.
- Study the robustness of our conclusions to the choice of numerical methods of calculating derivatives and estimating exponents.
- Discuss extensions to other epidemic data and other time series.

The structure of the paper is as follows. We first present a general but brief review of the subject. Second, the theoretical underpinning of our Fisher information calculations is developed and discussed. Third, we present and discuss the data and the methods used to evaluate them. Fourth, we discuss the results from cumulative distributions, including the evidence for fat-tailed (or even scale-free) cumulative distributions and possible universality. Fifth, we discuss the results and their robustness. Lastly, we offer some conclusions.

# 2 Fisher Information

## 2.1 Theoretical description and motivation

The function now known as Fisher information (FI) was first developed by Ronald A. Fisher in 1922 [27]. While the origins of Fisher information, and perhaps the interests of Ronald A. Fisher, may have been inclined to statistical applications, Fisher information does have physical significance that we will now discuss.

Following the paths previously laid out in the scientific literature [28, 29, 30, 31, 32, 33, 34], let's consider then the observation of an arbitrary variable $x$ where numerical values are collected as a function of some related ordering parameter $y$. Let's further consider that we are interested in learning about phenomena represented by $x$, and, perhaps, obtaining a value for a related parameter $\theta$ from the observations. For such a case, the Fisher information ($I$) is defined by,

$$I(\theta) = \int \left[\frac{\partial \ln p(x|\theta)}{\partial \theta}\right]^2 p(x|\theta)dx \tag{1}$$

where $I(\theta)$ is the information that can be obtained about parameter $\theta$ from observations of $x$, $p(x|\theta)$ is the probability density of observing a particular value of $x$ in the presence of $\theta$, and the integration is performed over all available values of $x$. Note that if the variable $x$ is unrelated to $\theta$, then the partial derivative in the integrand is zero, and Fisher information is zero as well, i.e., no information about $\theta$ can be obtained from observing $x$.

Philosophically, Equation (1) implies the existence of an information transfer process from phenomena that exist in reality to the data collection, and to the analysis of the data, which can then lead to knowledge, perhaps in the form of a value for a parameter, a constant of nature, or a law of nature. This process is illustrated in Figure 1, where we consider the collection of values of the aforementioned observable $x$, and where the analysis of $x$ can in principle lead to $I(\theta)$, the information about $\theta$ that is present in $x$. Note that the transfer of information from real phenomena to data has losses, and that the transfer of information from data to Fisher information has losses as well. Hence, it is not possible to obtain perfect information about reality from any observations, i.e., direct access to reality is not possible.

While Equation (1) is foundational to Fisher information theory, its practical evaluation is difficult because it requires the computation of the partial derivative of the probability density $p(x|\theta)$ with respect to an unknown parameter $\theta$. The difficulty can be managed by invoking the fact that the conditional probability density $p(x|\theta)$ is shift invariant with respect to $\theta$.

The formal derivation of a version of Equation (1) under shift invariance is as follows. Define a new variable $x' \equiv x - \langle x \rangle$ where $\langle x \rangle$ is the mean value of $x$, and let $\theta = \langle \mathrm{x} \rangle$. In the case of $x(y)$ as a function of ordering parameter $y$, $\langle x \rangle$ is given by,

$$\langle x \rangle = \frac{1}{y_f - y_i} \int_{y_i}^{y_f} x(y) dy, \tag{2}$$

where the range $y_f - y_i$ is the range over which values of $x$ were collected from the initial $i$ to the final $f$. Since $\langle x \rangle$ is constant over the range of observations, then $dx = dx'$, and a new probability density function can be defined $p(x|\langle x \rangle) = p'(x'|\langle x \rangle) = p(x') = p(x)$. The second equality implies that the fluctuations $\mathrm{x} - \langle \mathrm{x} \rangle$ are independent of the value of $\langle \mathrm{x} \rangle$. This result is quite general, as the most fundamental physical effects obey this form of shift-invariance [28].

**Flow of Information**

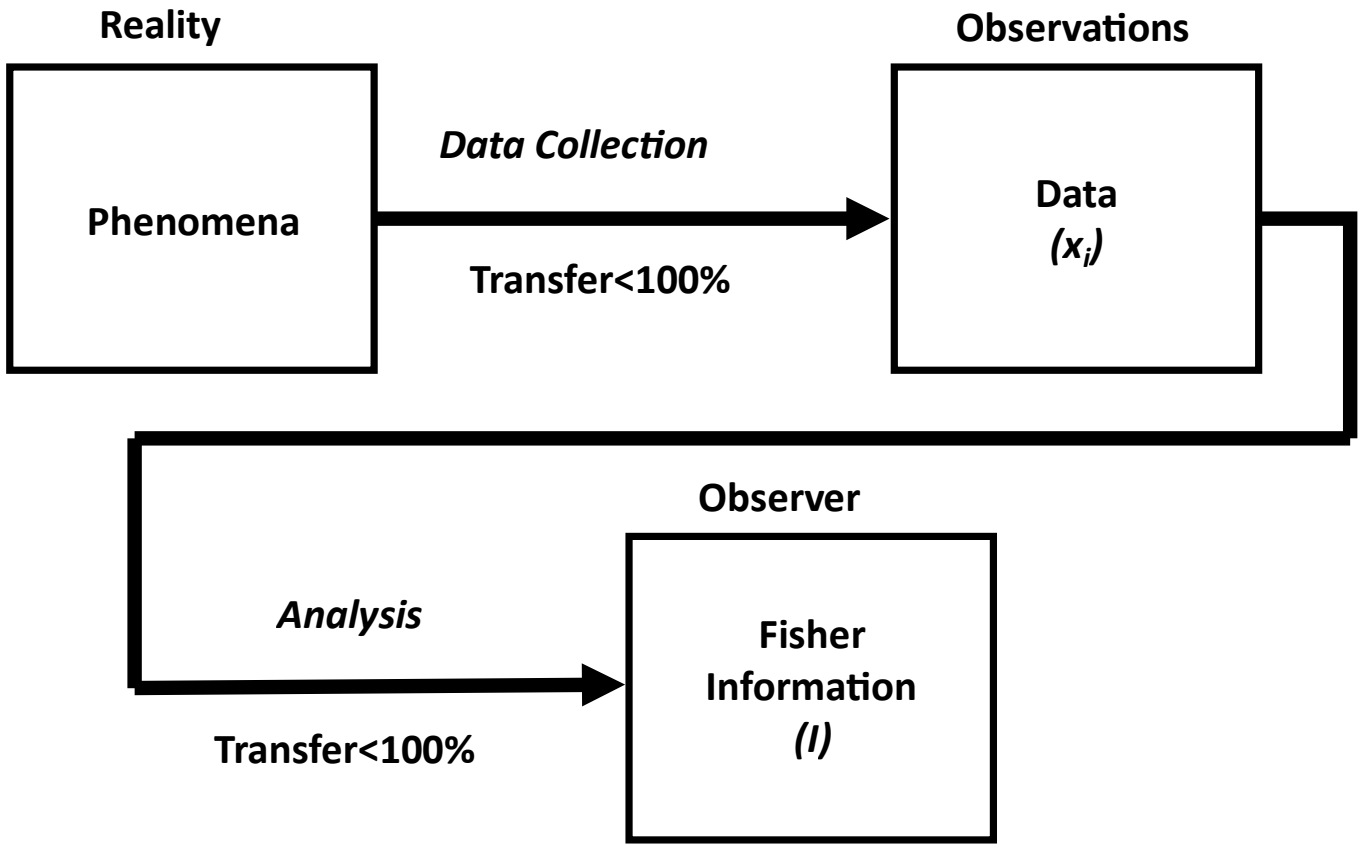

Figure 1: Illustration of the information transfer process implied in the definition of Fisher information, where observation of reality leads to data from which some form of knowledge can be derived.

Equation (1) can then be transformed into,

$$I = \int_{x_i}^{x_f} \left[\frac{d \ln p(x)}{dx}\right]^2 p(x)dx, \tag{3}$$

where the Fisher information ($I$) does not depend on $\theta$, $p(x)$ is the simple probability density for observing a particular value of $x$, and where $x_f$ and $x_i$ represent the initial and final values of $x$, respectively. The Fisher information in Equation (3) represents the information available in general from the analysis of the data on observable parameter $x$. Note that here there are no assumptions about what the proposed use of the information may be. Equation (3) will be used throughout this work.

As already mentioned, and as a practical matter, the numerical values of $x$ have to be collected according to some ordering parameter $y$. Hence, $x(y)$ can be treated as a function of $y$. The most widely chosen interpretations for $y$ are probably time $t$ and space $s$. If the ordering parameter $y$ is time $t$, then the collection of values $x(t)$ represents a time series. If $y$ is space $s$, then the collection of values $x(s)$ represents values of $x$ at particular points in space $s$. In this work, we focus on the case where $y$ represents time and where $x(t)$ is a function of time.

Equation (3) can be further modified by invoking the chain rule so that $dx(t) = [dx(t)/dt]dt$. In addition, for observations over time, there is a one-to-one correspondence between data and the time when it was collected, i.e., every data point has a corresponding time. This can formally be expressed as $p(x(t))dx = p(t)dt$, where $p(t)$ is the probability density of observing a particular time t. The likelihood of observing any time $t$ is the same throughout the time interval $t_i$ to $t_f$ corresponding to the final and initial observation, and $p(t) = 1/(t_f - t_i)$. The probability density $p(x)$ can then be expressed as,

$$p\big(x(t)\big) = \frac{1}{t_f - t_i} \left[\frac{dx(t)}{dt}\right]^{-1}. \tag{4}$$

Inserting the previously obtained chain rule result for $dx(t)$ and Equation (4) into Equation (3) yields (Mayer et al., 2007) [3] an easily computable expression for the Fisher information $I$ in the form of,

$$I = \frac{1}{t_f - t_i} \int_{t_i}^{t_f} \frac{(R'')^2}{(R')^4} \, dt, \tag{5}$$

where $R''$ and $R'$ represent an acceleration and velocity given by,

$$R' = \frac{dx(t)}{dt}, \tag{6}$$

$$R'' = \frac{d^2x(t)}{dt^2}. \tag{7}$$

The observable variable of interest $x$ could itself be a function not only of time but also of other related observable variables that are also dependent on time. For example, the number of infections within a nation-state during a pandemic can depend on the size of the population, the frequency of exposure to the virus, the number of immune people in the population, and probably many other factors. In this case, we consider that $x(x_1(t),x_2(t),...,x_n(t))$ where the $x_i$ represents the factors that determine $x$. The relationship between $x$ and the $x_i$ exists in some space. We call this space the phase space of the system, and then we can consider $x$ as a point in a space where the $x_i$ are the coordinates. If the phase space is a linear space, the Euclidean metric can be used to construct the relationship,

$$x(t) = \sqrt{\sum_{i=1}^{n}[x_i(t)]^2} \tag{8}$$

and Equations (6) and (7) are now written as,

$$R' = \sqrt{\sum_{i=1}^{n}\left(\frac{dx_i}{dt}\right)^2} \quad , \tag{9}$$

$$R'' = \frac{1}{R'} \sum_{i=1}^{n}\frac{dx_i(t)}{dt}\frac{d^2x_i(t)}{dt^2} \quad , \tag{10}$$

where $R'$ and $R''$ can be interpreted as a velocity and acceleration tangential to the system path in its phase space. Equation (5) and Equations (9) and (10) will be used to compute Fisher information throughout this work.

## 2.2 Elaboration of the FI integrand

The Fisher information in Equation (5) represents the information obtainable from a particular set of observations of the variable $x$ in the time period $t_i$ to $t_f$. In the limit of there being only one observation of $x$ ($t_i = t_f$) the integral in Equation (5) is zero and the Fisher information is zero as well. Hence, three is the minimum number of observations for there to be non-zero Fisher information. Two observations of $x$ are needed to compute one tangential velocity $R'$, and two tangential velocities are needed to compute one tangential acceleration $R''$. In such a case, $t_f - t_i = \Delta t$ where $\Delta t$ is the time interval over which the observations were conducted, and Equation (5) simplifies to,

$$I \approx \left[\frac{(R'')^2}{(R')^4}\right]_{\Delta t} \Delta t \tag{11}$$

Equation (11) can be used to further explore the interpretation of Fisher information. Note that $I$ decreases as the velocity $R'$ increases to the $4^{th}$ power at constant acceleration $R''$, and that $I$ also decreases as the velocity $R'$ remains constant while the acceleration $R''$ decreases to the square. For real dynamic systems, however, $R'$ and $R''$ are unlikely to be independent, and holding one constant while the other changes is probably no more than a thought experiment.

## 3 Data and methods

The COVID-19 pandemic data used in this study were collected by the Johns Hopkins University [13] repository in the United States of America. These data were used for both the number of infections and the number of deaths. It should be noted that, to the best of our knowledge, rigorous data collection started on 22 January 2020, and Johns Hopkins University ended data collection on 3 April 2023. Data for the World, India, the United States of America, Japan, Germany, Chile, and Israel were used in this study. It was felt that this collection was a reasonably adequate representation of the behavior of the COVID-19 pandemic.

The ”raw” data consisted of total or cumulative confirmed infections and deaths recorded daily. The daily numbers of infections and deaths were computed by subtracting the numbers of infections or deaths on a given day from those of the previous day. The expressions used for the daily infections $DC_i$ and the daily deaths $DD_i$ for day $i+1$ are,

$$DC_i = C_{i+1} - C_i \tag{12}$$

$$DD_i = D_{i+1} - D_i \tag{13}$$

where $C_i$ and $C_{i+1}$ and $D_i$ and $D_{i+1}$ are the cumulative numbers of infected cases and deaths in days $i$ and $i + 1$, respectively.

The daily infection cases were then normalized by the **mean** value of the time series for the World and for each specific country. The same procedure was applied to the data for daily COVID-19 deaths. This was necessary because the wide range of human population numbers would have made a side-by-side comparison difficult. The results are shown in Figs. 2 and 3.

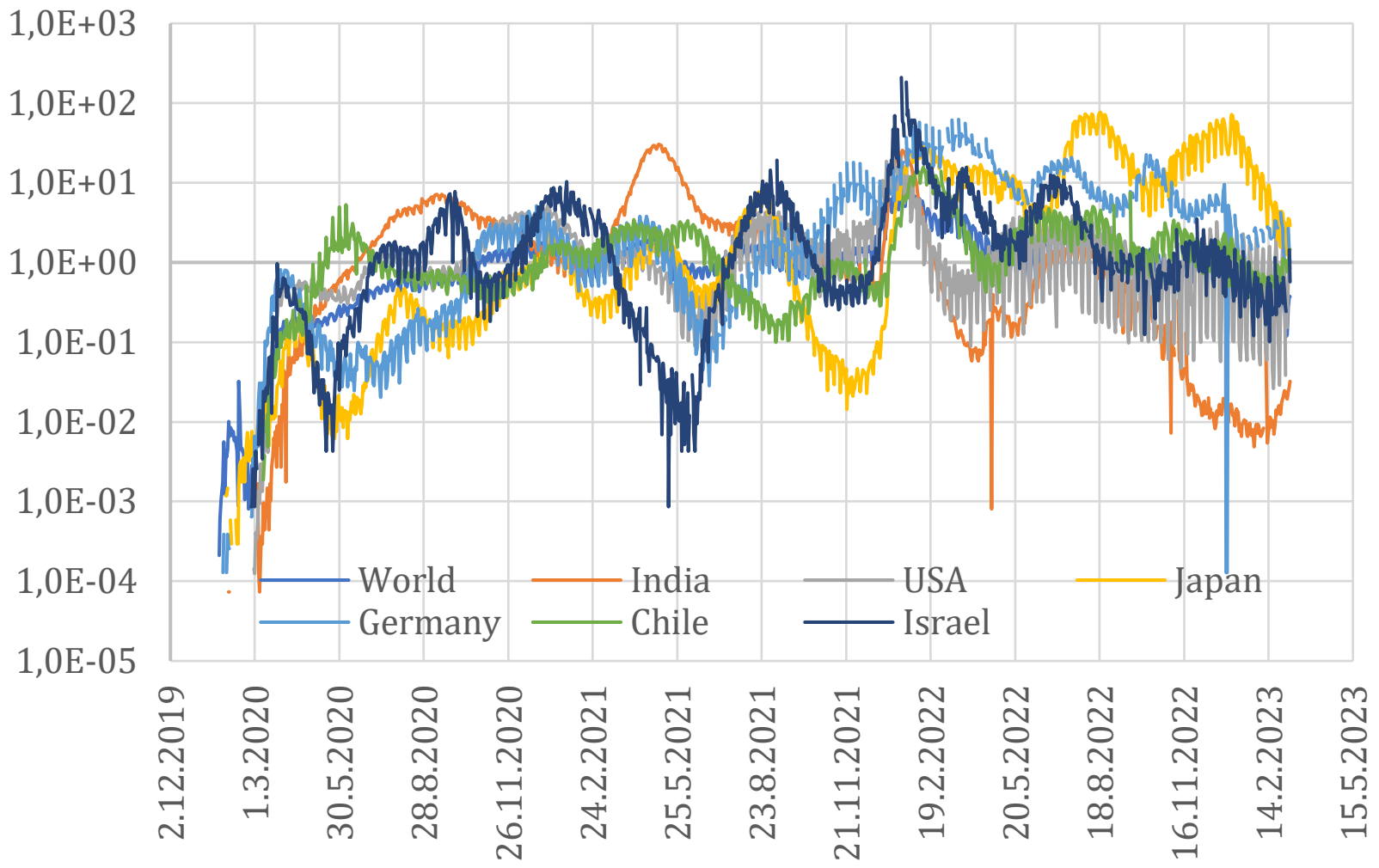

Figure 2: Time series for the number of COVID-19 infections during the pandemic. Included are the series for the entire World, India, the United States of America, Japan, Germany, Chile, and Israel. The time series were normalized by the mean value for each time series.

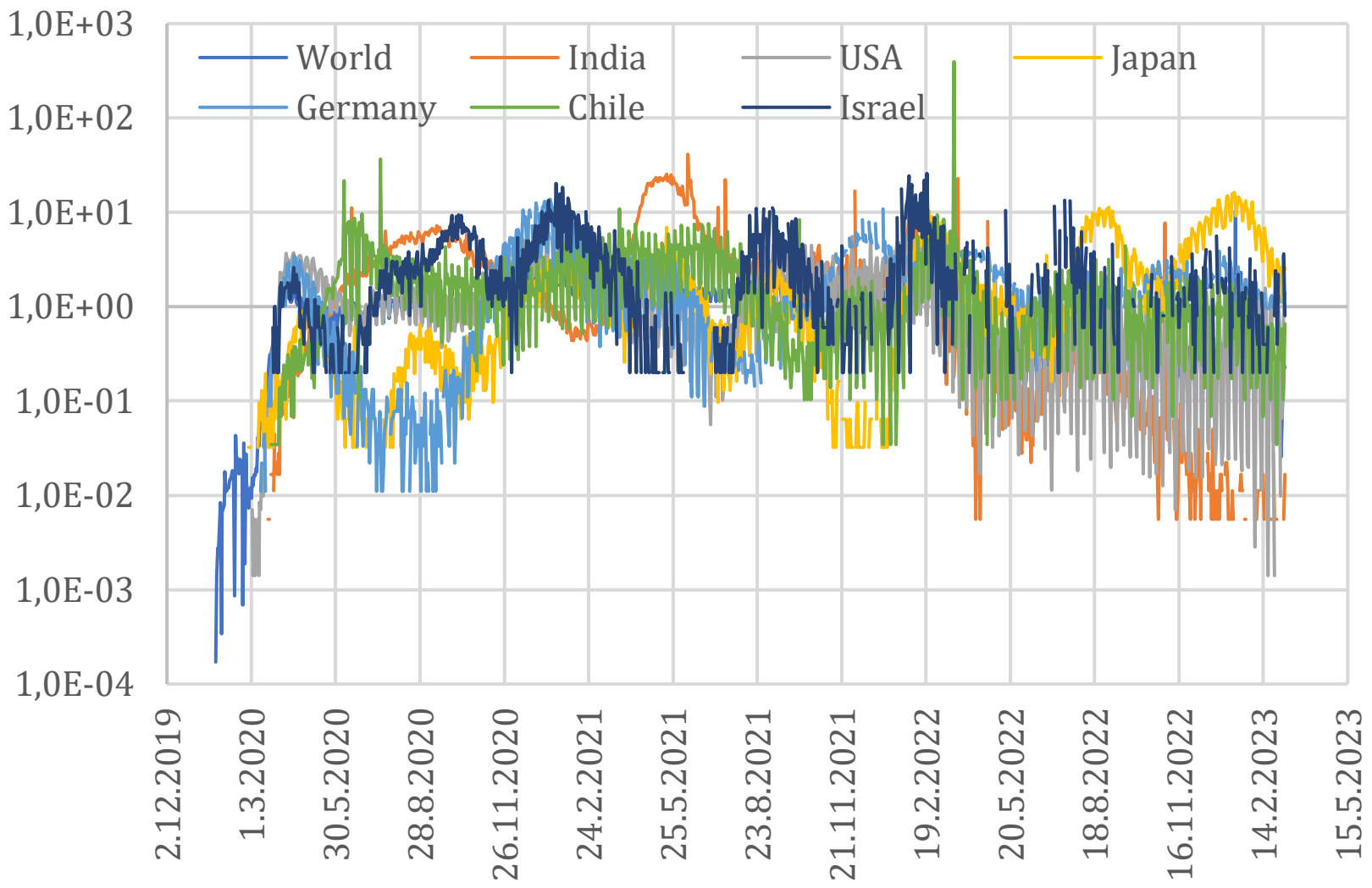

Figure 3: Time series for the number of COVID-19 deaths during the pandemic. Included are the series for the entire World, India, the United States of America, Japan, Germany, Chile, and Israel. The time series were normalized by the mean value for each time series.

Using the daily numbers of infections and deaths for the World, the cumulative probability density functions were computed and are presented in Fig. 4 (daily cases) and Fig. 5 (daily deaths).

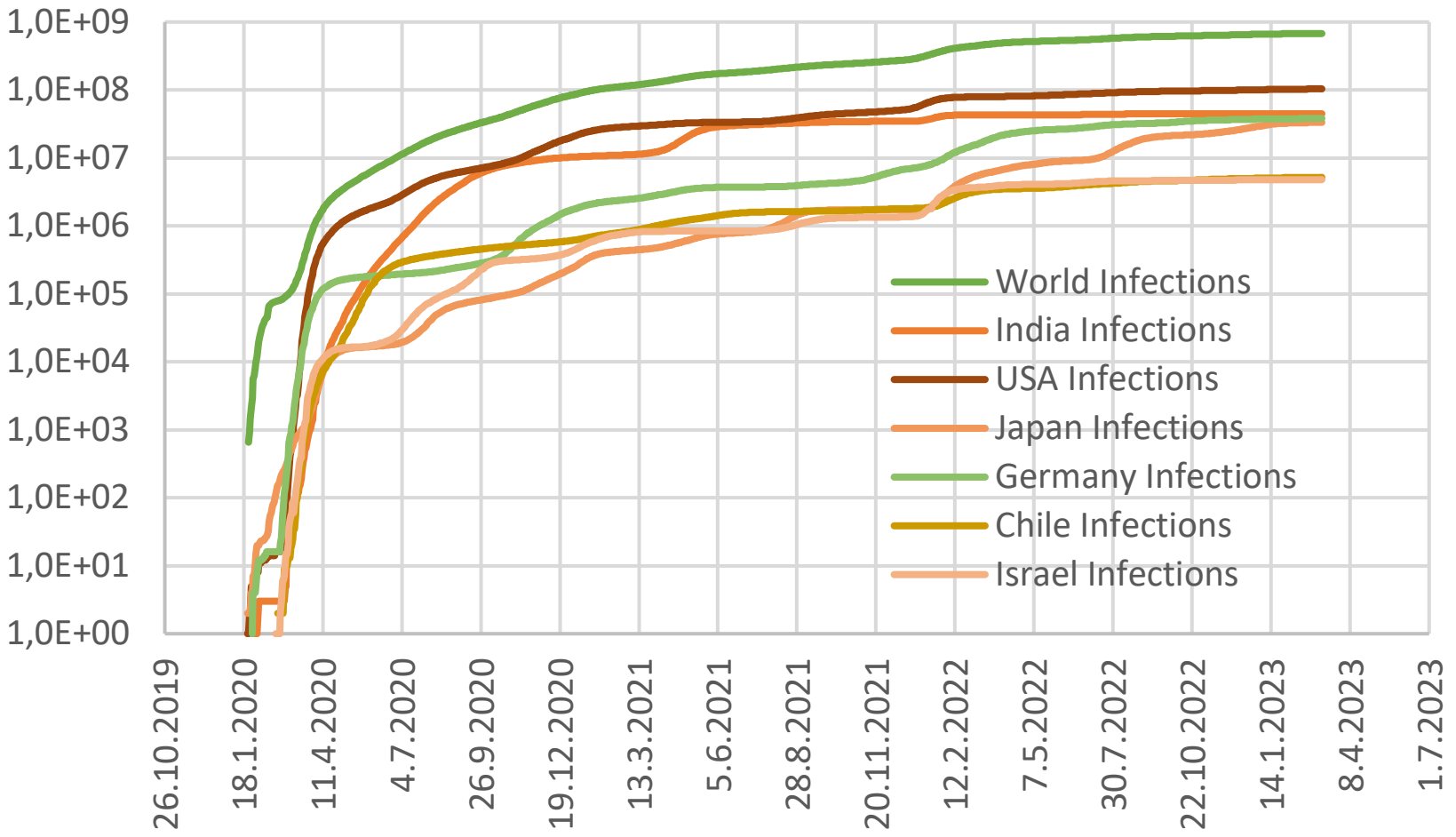

Figure 4: Cumulative number of infections during the COVID-19 pandemic. Included are the series for the World, India, the United States of America, Japan, Germany, Chile, and Israel. The time series represent actual numbers of recorded infections.

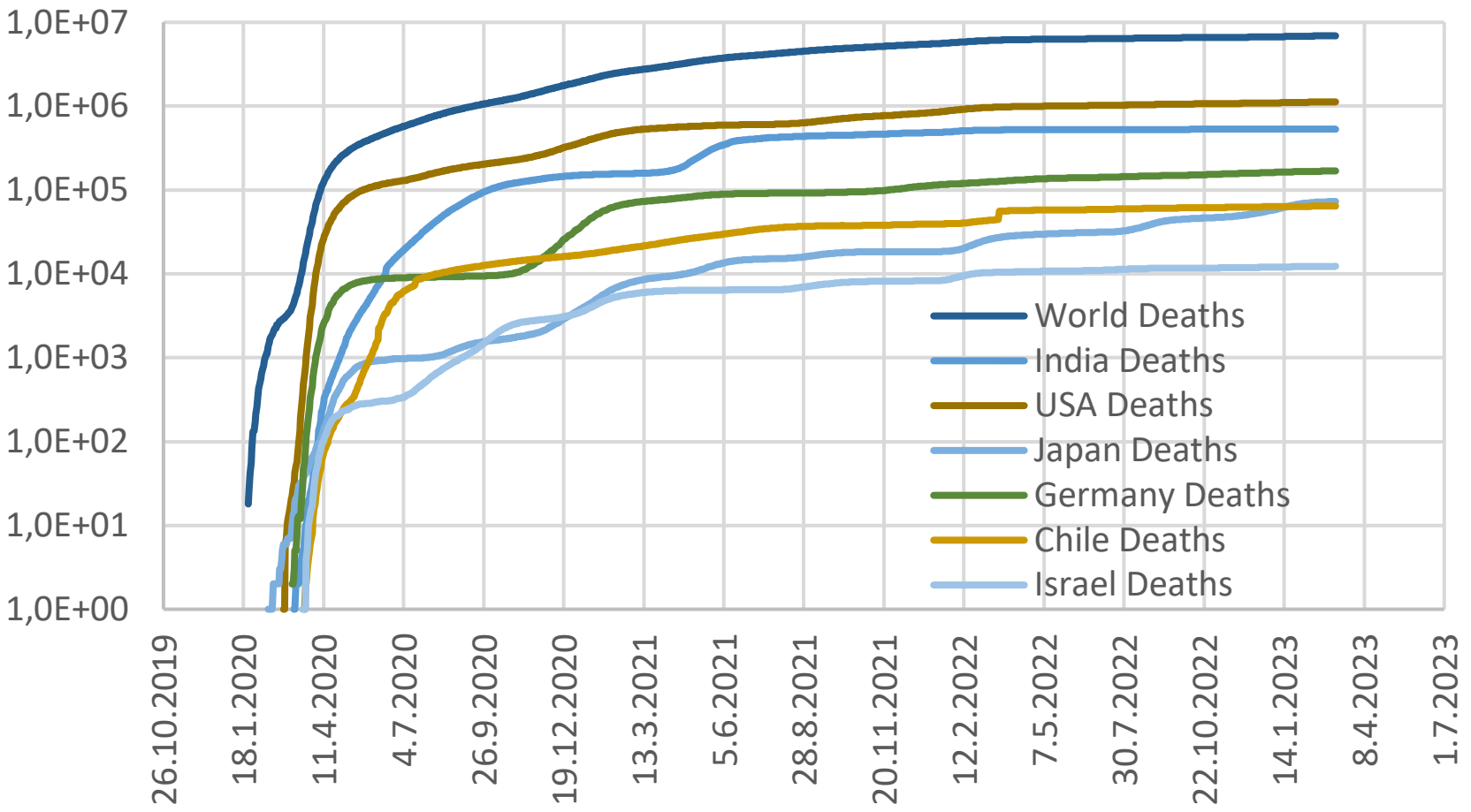

Figure 5: Cumulative number of deaths during the COVID-19 pandemic. Included are the series for the World, India, the United States of America, Japan, Germany, Chile, and Israel. The time series represent actual numbers of recorded deaths.

The calculation of the Fisher information integrand in (5) and the Fisher information measure (11) must be performed numerically since no models are available that would precisely describe the data analytically (should they exist at all). The choice of a scheme for the numerical calculation of derivatives required to obtain the Fisher information integrand necessarily introduces some level op approximation into our results. To assess the level of dependence of our results on the derivative calculation scheme, we employ three such schemes: 1) Euler scheme, 2) Three-point scheme and 3) Five-point scheme. The level of common features, i.e. similarities of results obtained using different schemes, allows us to get a better perspective of the generality and/or universality of our results. The details of expressions for numerical approximations for the first and second derivative are given in the Appendix.

# 4 Fisher information cumulative distributions

The central quantity studied in this paper is the Fisher Information integrand

$$I_1 = \frac{(R'')^2}{(R')^4}. \tag{14}$$

To facilitate the comparison of results among the studied countries/regions, three different normalizations of the $I_1$ time series are employed: 1) by the minimum value, 2) by the mean value, and 3) by the median value. In the next step, a logarithm with base 10 is taken of the normalized $I_1$, and a histogram of these values is constructed. In the final step, histogram values are used to approximate the probability distribution, and the cumulative probability distribution is finally obtained. The results for the normalized $I_1$ values are given in Figures 6-9.

The results for the normalization by the minimal value are displayed in Figures 6 and 7, the results for the normalization by the mean value are displayed in Fig. 8, and the results for the normalization by the median value are displayed in Fig. 9. The plots of the cumulative distributions for individual countries/regions in these Figures are of the same form and are shifted by the differences between logarithms of the minimal, mean, and median $I_1$ value.

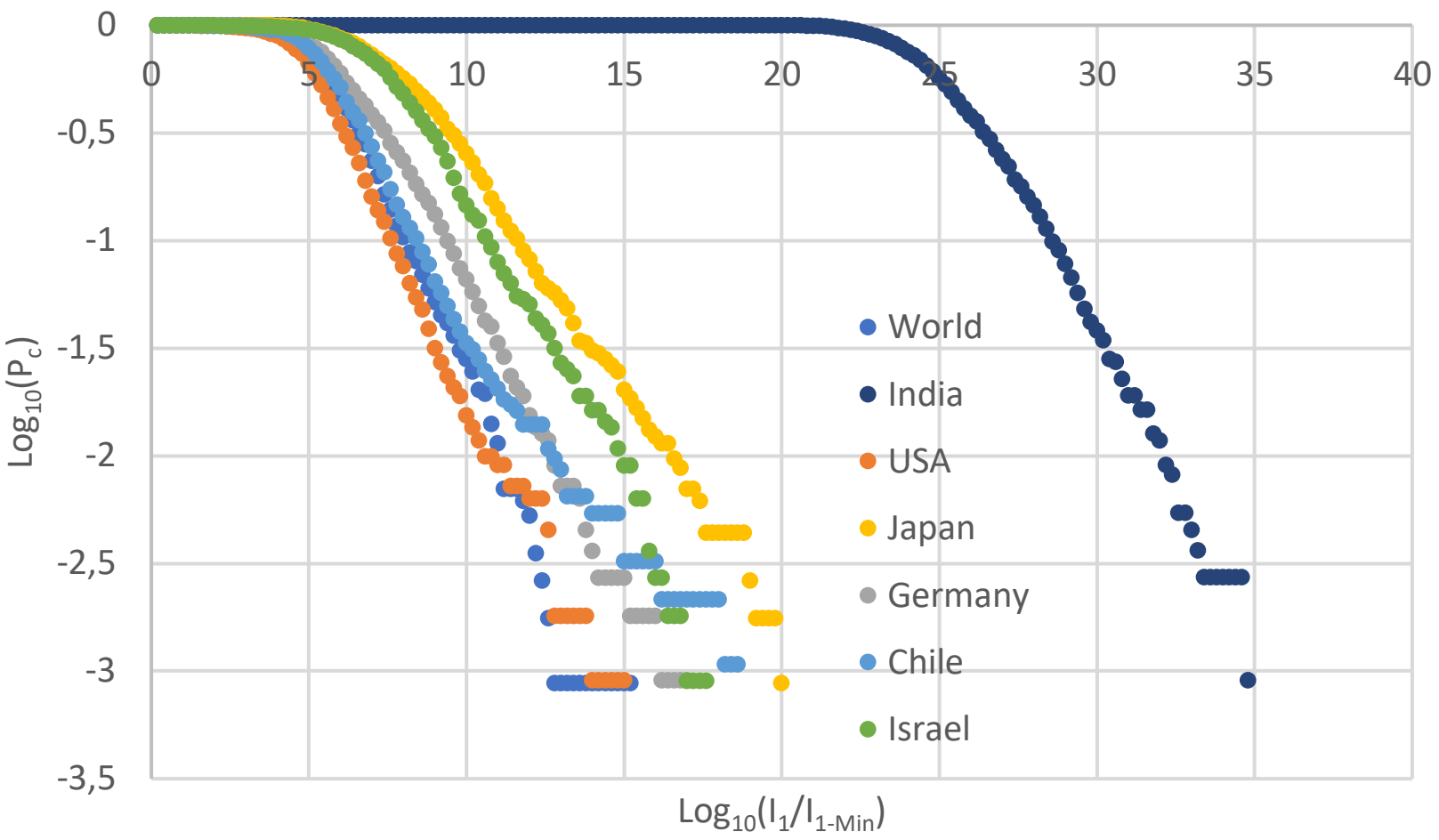

Figure 6: Log-log plot of cumulative distributions of the Fisher information integrand in the Five-point scheme derivative scheme normalized by the minimal value for each of the studied countries and the World.

Note in Figure 7 the comparison of the cumulative probability as a function of the normalized integrand of the Fisher information computed under three numerical derivative schemes for the World. The data for the World was chosen because it comes from the widest range of sources and was considered relatively robust to systemic and random errors. Figure 7 indicates that the results are not very sensitive to the choice of derivative scheme.

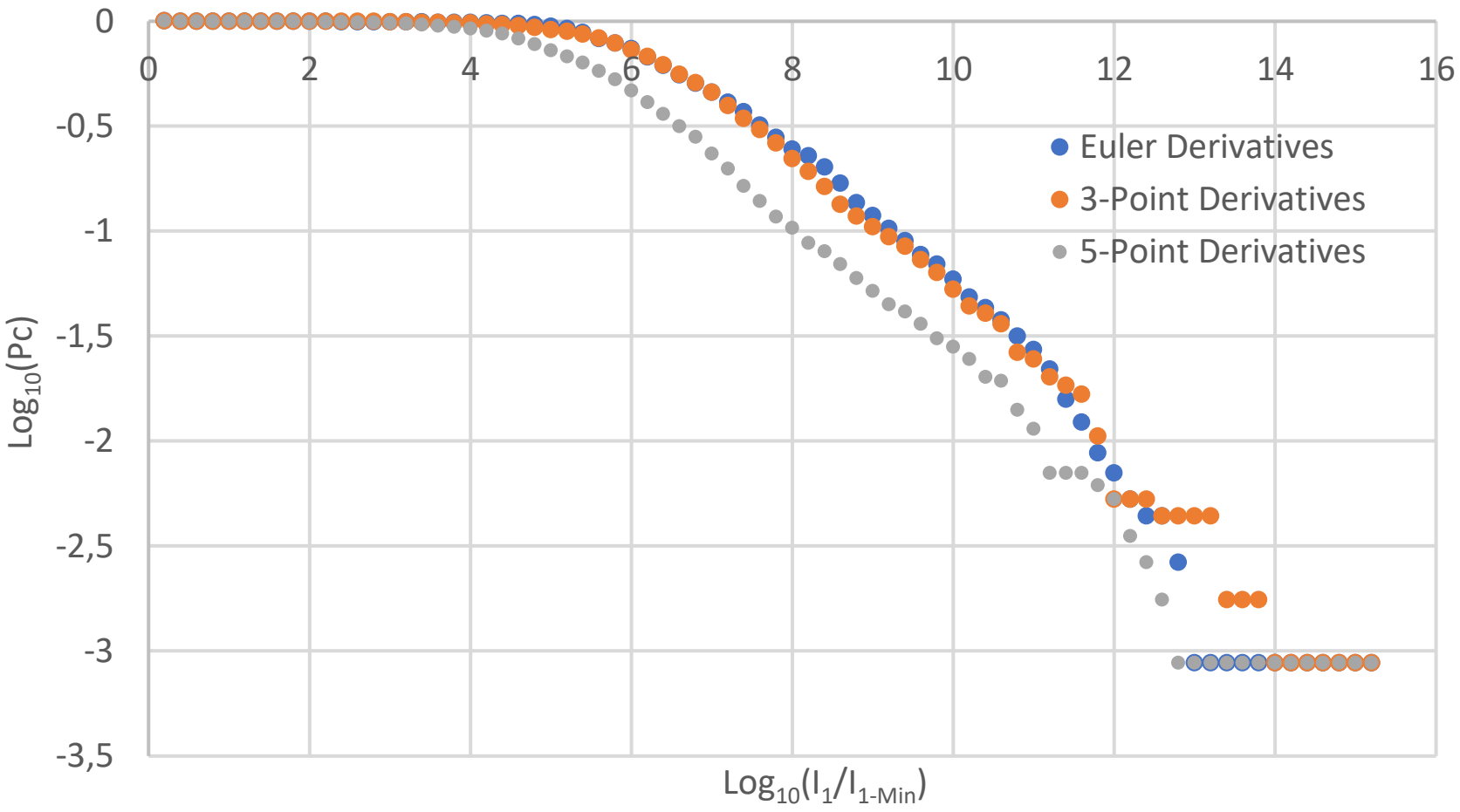

Figure 7: Comparison of the calculation for the World of the cumulative probability versus the integrand of the Fisher information normalized by its minimum value. The calculation was conducted using three numerical derivative schemes: Euler, Three-point, and Five-point approximations.

The cumulative distributions obtained by normalization by the median show very close overlap, which is indicative of some form of universal behavior. Since the studied countries and the World are very different in size and population, and the dynamics of the COVID-19 pandemic and the response to it were very different and uncorrelated in them, very near overlap of the cumulative probability density functions puts additional weight on the claims of universality.

Another important characteristic of the obtained CDFs is their form visible in the log-log plots. That is, all CDFs have the property of broad distributions, exhibiting fat tails. Moreover, CDF curves have straight segments which stretch over many decades (in the range of five to ten). These straight segments indicate the power-law behavior of probability density functions in their tails. The power-law exponents for the studied countries/regions are small in absolute value and numerically close. In particular, the measured exponents for CDFs are within or close to the interval between -0.3 and -0.2 (see tables below).

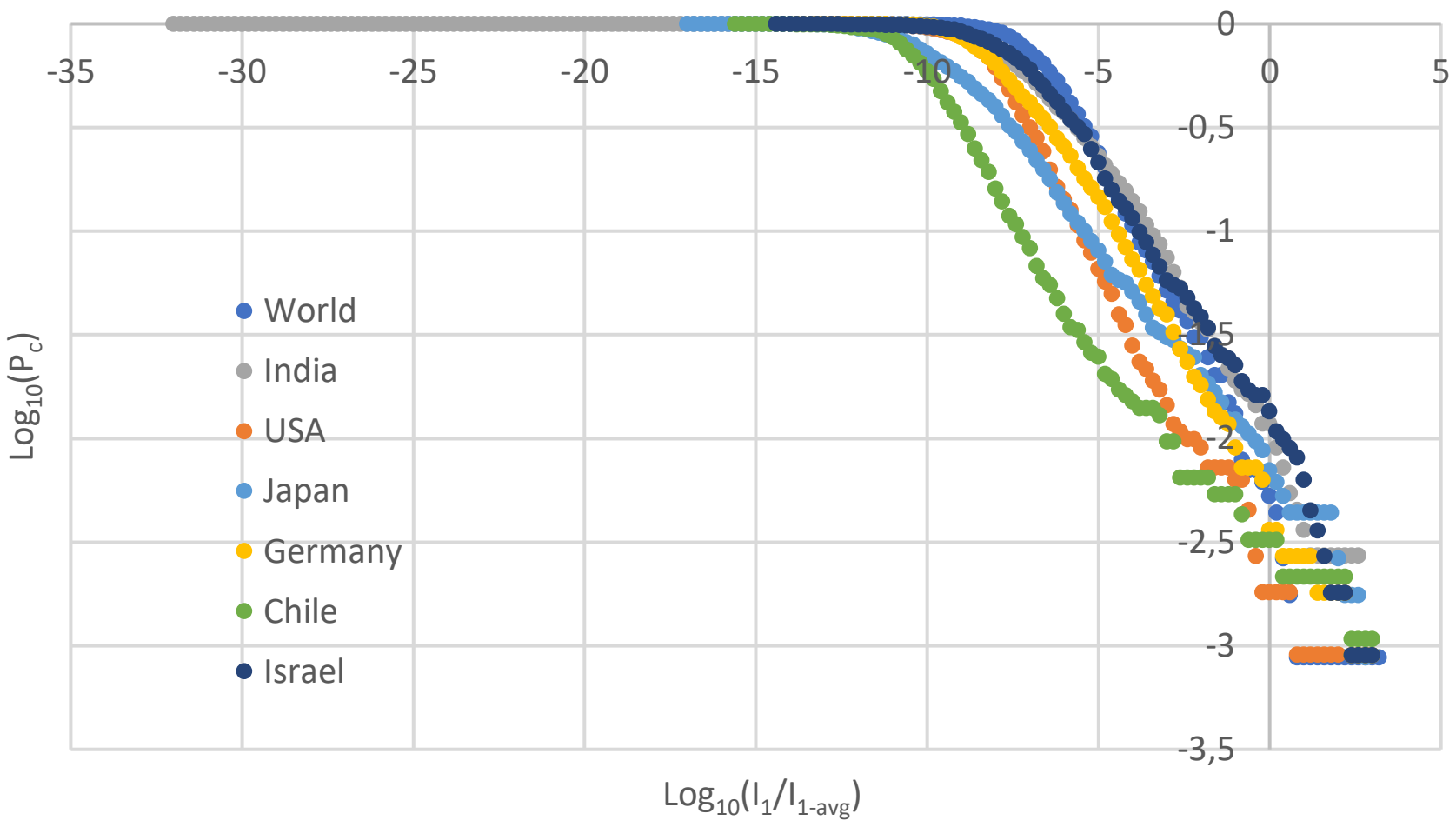

Figure 8: Log-log plot of cumulative distributions of the Fisher information integrand in the Five-point scheme normalized by the mean value for each of the studied countries and the World.

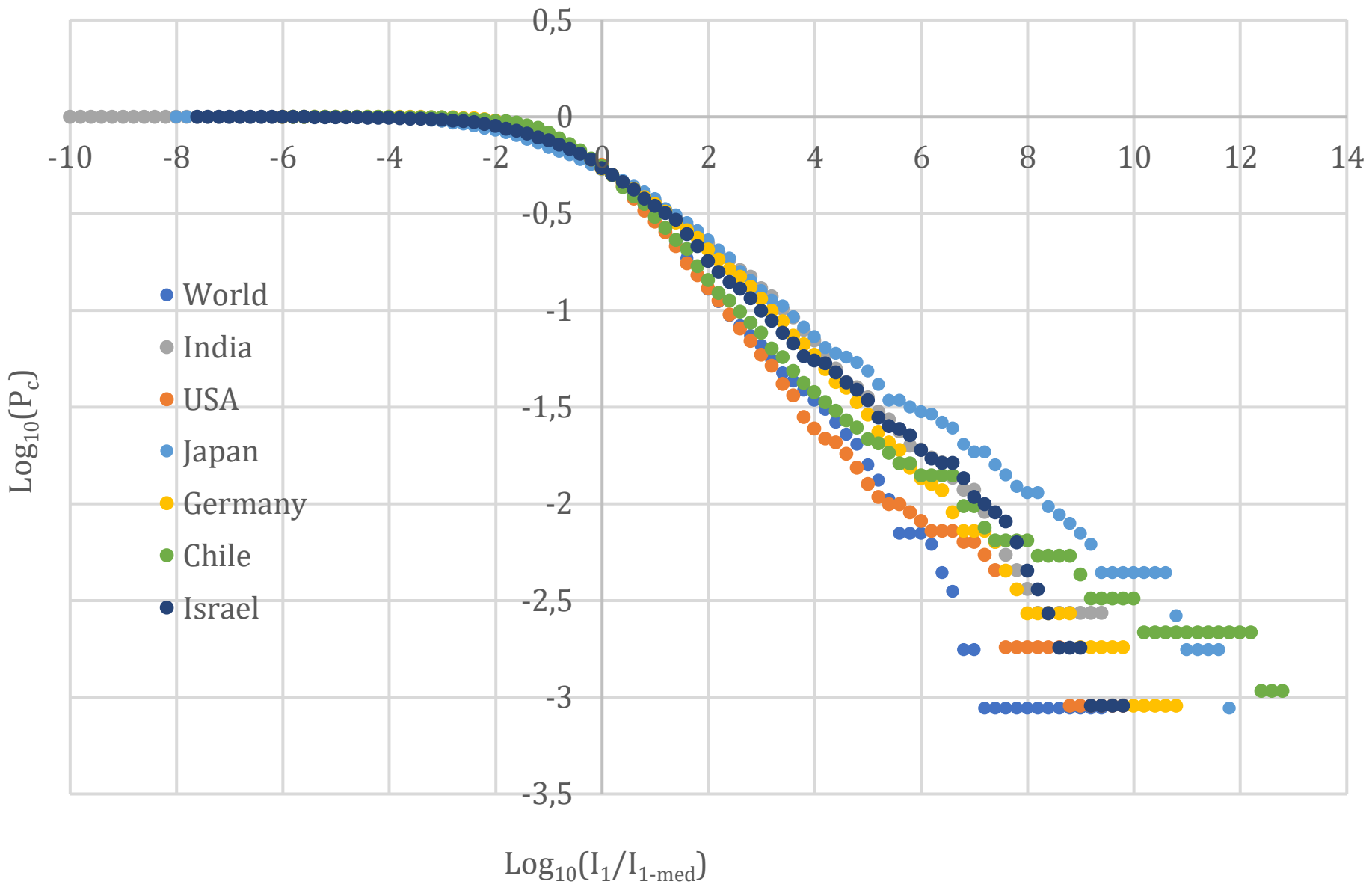

Figure 9: Log-log plot of cumulative distributions of the Fisher information integrand in the Five-point numerical derivative scheme normalized by the median value -for each of the studied countries and the World.

# 5 Discussion

The exponents were determined from the straight-line segments in the log-log plots of the Fisher Information Integrand cumulative distribution. A common and apparently linear segment ($0 \le Log_{10}(I_1/I_{1-med}) \le 5$) was used to estimate the exponents for the World and all six countries included in the study. The results for the world and for the six studied countries are presented in Table 1. The results in the table show that the values of the exponents are numerically close. In conclusion, the exponents of the straight segments of cumulative distributions do not seem very sensitive to the details of the procedure used to calculate them, and there is a near universality in the behavior of the cumulative distributions. This is notable because the input variables (Figures 2, 3, 4, and 5) show very different behavior in time.

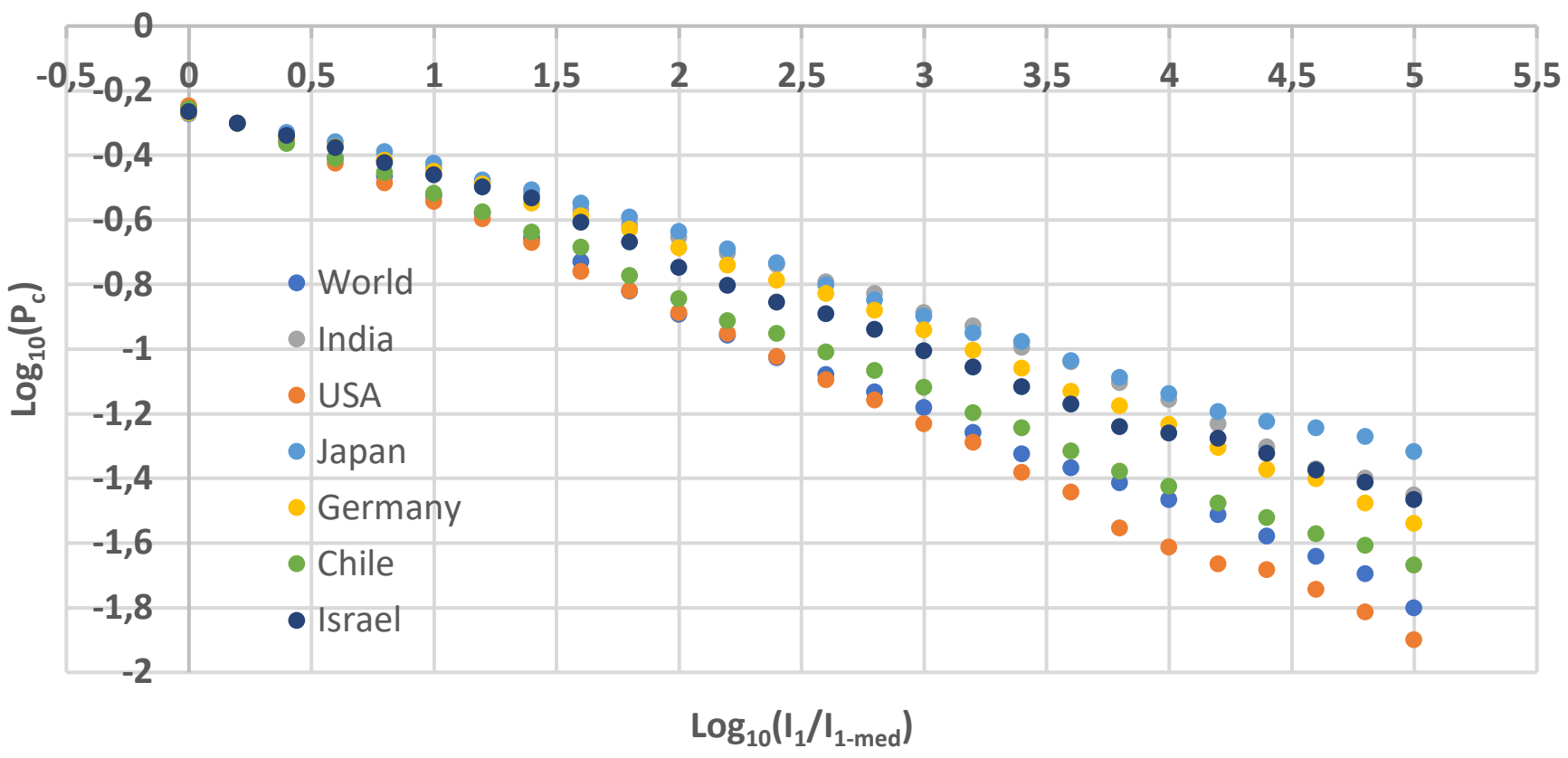

Figure 10. Log-log plot of cumulative distributions of the Fisher information integrand for the common linear interval for the World and the states studied in the Five-point numerical derivative scheme, normalized by the median value for the studied countries and the World.

Table 1: Exponents $a$ and $R^2$ for the World and six countries for Fisher Information integrand cumulative distributions for the interval shown in Figure 10. The derivatives are calculated in a Five-point scheme.

| Region/ State | World | India | USA | Japan | Germany | Chile | Israel |
| --- | --- | --- | --- | --- | --- | --- | --- |
| $a$ | -0.31 | -0.24 | -0.34 | -0.22 | -0.26 | -0.29 | -0.25 |
| $R^2$ | 1.00 | 0.99 | 1.00 | 1.00 | 0.99 | 1.00 | 1.00 |

It can also be noted that the values of all of the exponents are within two standard deviations (STD=0.04) from the mean value of all exponents ($<a>= -0.27$). This is important because, according to Chebyshev's Theorem, “the proportion of observations falling within $k$ standard deviations from the mean is at least $1 - 1/k^2$.” The theorem is applicable for any probability distribution, and the implication is that the fraction of valid observations intended to obtain a value for an unknown parameter must always follow the theorem. In the case of these exponents, the fraction of values within two standard deviations from the mean is 0.75. This is evidence that the exponent ($a$) may indeed be a universal quantity, and that the values in Table 1 are simply particular observations of the parameter $a$. This, however, may require further research.

The observation that the values of the exponents are close for the linear section of the cumulative distribution curves is remarkable. The reason is that the six countries studied pursued very different counter-pandemic measures and policies. This would indicate that there may be an underlying universal dynamic or self-organizing mechanism at work. While this may be true for most, if not all, observable dynamic systems, the fact that it may be present in a very complex and highly interacting system (individual persons, the human community, an evolving virus, medical science, medical institutions, political authorities, etc.) is important.

Another interesting observation may be attributed to the calculated values of the exponents. The countries with a known homogeneous and coordinated nationwide response to the COVID-19 pandemic (such as Japan, Israel and Germany) have higher values (smaller in absolute value) of exponents, whereas regions and countries with a heterogeneous and less coordinated response to the pandemic (such as the World and the USA) have lower values of exponents (bigger in absolute value). The probability distributions with higher values of exponents decline more slowly and have a bigger probability for large values of the stochastic variable. These findings lend further support to the interpretation of Fisher information and its integrand as measures of system predictability and controllability [26].

One last but important observation is that $I_1$ is a measure of the information on the state of the system dynamics available to an observer of the data. This is important because having information on the state of the dynamics of a system is required by any effort to control or alter the trajectory of the system. Such information is necessary to construct mathematical models and also to create measures and policies that are effective. Hence, the controllability of the system hinges on the availability of information. Figure 10 shows log-log plots of the integrant of the Fisher information ($I_1$) and the cumulative probability of observing that value of $I_1$ is no lower than a specific value, e.g., $I_1(x)$. These being log-log plots, the differences are large, and there is, therefore, a significant difference in the controllability of the pandemic between the six countries studied.

The appearance of fat-tailed and, especially, scale-free probability distributions is frequently interpreted as a signature of complexity of the studied system. Such a signature in the COVID-19 time series would not be surprising since the social dynamics during pandemics are clearly a complex phenomenon and one could expect that this complexity is, in one way or another, also present in the time series describing the epidemic. On the other hand, the Fisher information integrand is a strongly nonlinear function, and it is reasonable to ask to what extent the exact mathematical form of Eq. (14) and the way it is calculated affects and contributes to the observed fat-tailed probability distributions. If the mathematical form of Eq. (14) and the procedure of its calculation are of decisive importance, then the observed similarities in the obtained cumulative probability distributions would have a single explanation, i.e., all cumulative probability distributions were calculated using the same formula and the same technique and should, therefore, have the same (or very similar) properties. If, on the other hand, the nonlinear mathematical form and technique of calculation are not of much importance, the observed similarities should be interpreted as coming from common features of the epidemic stochastic processes which would point to process universality for epidemics in the studied countries and the World. Preliminary investigations of this important topic represent a big challenge for future work.

The obtained results raise many questions for future work. Although Fisher information scaling properties have been calculated for several countries and the World, it should be possible to perform such analysis for all countries with sufficiently complete data from the Johns Hopkins database. Such a comprehensive study would provide much more significance to the issue of possible universality of Fisher information scaling properties in COVID-19 time series. The observed scaling properties of Fisher information integrand distributions further suggest at least two interesting research directions. First, the Fisher information measure can be calculated for any set of time series describing some common stochastic process. It would be interesting to see if the same type of similarities can be observed for datasets describing other epidemic processes such as seasonal flu or malaria. A step further would be to study if common scaling properties can be found in meteorological and climatological time series or various stochastic processes in financial markets and economics in general. Second, it would be interesting to investigate if some similarities in scaling properties appear for other information measures, such as entropy.

# 6 Conclusions

The concept of Fisher information was successfully applied to system analysis in many important fields of science. In these previous works, the focus was on calculating Fisher information for (quasi) periodic systems and on characterizing different dynamical regimes by (significantly) different values of the Fisher information. In a recent paper [26], the analysis was concentrated on the time series of Fisher information for systems which are not necessarily (quasi) periodic. In the present paper, we shift our interest to the statistical properties of Fisher information integrand time series. Fisher information integrand time series were calculated for the World and several nation states: the United States of America, India, Japan, Germany, Israel and Chile. It is found that FI probability distributions exhibit broad distributions with fat tails. Parts of the (cumulative) probability distribution function are very well described by power laws over many decades. The exponents in the power law segment of the cumulative probability distribution functions are surprisingly close and concentrated near the interval between -0.2 and -0.3. Using the normalization of the Fisher information integrand by the dataset median value, a very close overlap of the cumulative probability distribution functions is obtained. It is shown that these statistical properties are robust to the choice of the derivative calculation scheme. Given a very different environment and counter-epidemic response in different countries and regions, the obtained results are a strong argument in favor of the existence of underlying self-organization processes which govern the course of epidemics. Before reaching a final conclusion, it will be necessary to investigate to which extent the scaling properties of the Fisher information integrand are influenced by its nonlinear dependence on the original time series. A naturally arising question, is whether these FI integrand scaling properties are also present for datasets in other fields, or even for other information measures; this is an important challenge for future work.

## Acknowledgements

The research of HS presented in this paper has been supported by the European Regional Development Fund under grant agreement PK.1.1.10.0007 (DATACROSS).

The research contribution by HC was carried out with the support of Project no. 2024-1.2.3-HU-RIZONT-2024- 00104 implemented with support provided by the Ministry of Culture and Innovation of Hungary from the National Research, Development and Innovation Fund, financed under the 2024-1.2.3-HU-RIZONT funding scheme.

## Appendix

In this Appendix, we explicitly write the expressions used to numerically approximate first and second derivatives of functions $f(t)$ required for the calculation of Fisher information. We assume that the numerical values of the function $f(t)$ are available at equidistant time values $t_i$, where $t_{i+1} - t_i = \Delta t = 1$. The formulae for the first and second derivatives are given for the schemes which we refer to as the Euler scheme, the Three-point scheme and the Five-point scheme.

### Euler scheme

The Euler scheme uses two consecutive values of the derivative of order $n$ for the calculation of the derivative of order $n + 1$ (taking the derivative of order 0 of the function to be the function itself). The expression for the first derivative is then

$$f'(t_i) = f(t_i) - f(t_{i-1}), \tag{15}$$

whereas

$$f''(t_i) = f'(t_i) - f'(t_{i-1}). \tag{16}$$

### Three-point scheme

The Three-point scheme is central difference scheme of the second-order in accuracy (measured by $\Delta t$) which uses three consecutive values of the function $f(t)$. The expressions for the first and second derivatives are:

$$f'(t_i) = \frac{1}{2}\left(f(t_{i+1}) - f(t_{i-1})\right), \tag{17}$$

and

$$f''(t_i) = f(t_{i+1}) - 2 f(t_i) + f(t_{i-1}). \tag{18}$$

### Five-point scheme

The Five-point scheme is a central difference scheme of the fourth order in accuracy (measured by $\Delta t$) which uses five consecutive values of the function $f(t)$. The expressions for the first and second derivatives are:

$$f'(t_i) = \frac{1}{12}\left(-f(t_{i+2}) + 8 f(t_{i+1}) - 8 f(t_{i-1}) + f(t_{i-2})\right), \tag{19}$$

and

$$f''(t_i) = \frac{1}{12}(-f(t_{i+2}) + 16f(t_{i+1}) - 30f(t_i) + 16f(t_{i-1}) - f(t_{i-2})). \tag{20}$$